\documentclass[sigconf,nonacm]{acmart}

\usepackage{booktabs}
\usepackage{multirow}
\usepackage{graphicx}
\usepackage{amsmath}
\usepackage{algorithm}
\usepackage{algorithmic}
\usepackage{xcolor}
\usepackage{array}
\usepackage{url}
\usepackage{stfloats}
\usepackage{float}
\usepackage{needspace}

\newcommand{\NQXXVIII}{2{,}564{,}269{,}152{,}506{,}723{,}832}
\newcommand{\NQXXVII}{234{,}907{,}967{,}154{,}122{,}528}
\newcommand{\NQXXVI}{22{,}317{,}699{,}616{,}364{,}044}

\begin{document}

\title{Independent GPU Computation of $Q(28)$ and the Limits of Somers Backtracking}

\author{Guangchao Yao}
\affiliation{%
  \institution{XiaoPeng Motors}
  \city{Beijing}
  \country{China}}
\email{yaogc@xiaopeng.com}

\author{Rendong Guo}
\affiliation{%
  \institution{XiaoPeng Motors}
  \city{Beijing}
  \country{China}}
\email{qiaojh@xiaopeng.com}

\author{Xiaoxu Zhu}
\affiliation{%
  \institution{XiaoPeng Motors}
  \city{Beijing}
  \country{China}}
\email{zhuxx12@xiaopeng.com}

\renewcommand{\shortauthors}{Yao, Guo, and Zhu}

\begin{abstract}
Let $Q(N)$ be the number of ways to place $N$ non-attacking queens on an
$N\times N$ board.  No closed form is known, so exact values come from
exhaustive search.  Recent color-decomposition methods have also computed
$Q(28)$; this paper presents an independent GPU computation with a different
algorithmic family, obtaining
$Q(28)=2{,}564{,}269{,}152{,}506{,}723{,}832$.
The solver fixes four border queens and keeps one representative per dihedral
orbit, and uses a GPU kernel that stores the full 16-byte state of every level,
indexes the stack by path depth, and schedules blocks in small preemptible
slices.  The tree reduction and kernel rate multiply to a $2.9\times$
single-card speedup over our previous GPU solver ($3.3\times$ on eight cards
with block-modulo balancing).  On eight RTX~5090 GPUs it computes $Q(27)$ in
8.54 days; for $N=28$, four groups of eight GPUs each ran one quarter of the
search in four chunks.  The campaign took 25.2 days and agrees exactly with
independent color-decomposition computations; the same configuration
reproduces the known 26-Queens count.  A design-space study explains why many
plausible optimizations are slower and why the backtracking line is near its
practical ceiling.\footnote{Code can be found at
\url{https://github.com/ygch/n_queens}.}
\end{abstract}


\maketitle

\section{Introduction}

The N-Queens problem asks for the number of ways to place $N$ mutually
non-attacking queens on an $N\times N$ board.  Finding one placement is easy
for every $N\ge4$, but exact counting is hard: no closed form is known, and
the only practical method is exhaustive search with backtracking
\cite{bell2009}.  Exact values have therefore served as a benchmark for
parallel computing for three decades.  Kise et al.\ solved $N=24$ on 68
Pentium~4 Xeon processors in 22 days \cite{kise2004}; Caromel et al.\ solved
$N=25$ on 260 machines in 185 days \cite{caromel2007}; Preu\ss er and
Engelhardt solved $N=26$ on an FPGA in about nine months \cite{preusser2009};
the Q27 project completed $N=27$ after slightly more than a year of FPGA
computation \cite{q27,preusser2017}.  On GPUs, Pantekis et al.\ reported
$N=24$ in 16 hours on eight GPUs and estimated about 17 months for $N=27$
\cite{pantekis2024}.  The int4/PTX solver \cite{yao2025} independently
verified the $N=27$ count, \NQXXVII, in 28.4 days on eight RTX~5090 GPUs.
Recently, color decomposition has also produced these larger exact values
along a different algorithmic line \cite{cherepanov2026colorsplit,webb2026pnqueens,salvi2026q30}:
Cherepanov reports $Q(28)$ in 436 hours on one GPU, Webb reports $Q(28)$ and
$Q(29)$, and Salvi computes $Q(30)$ and rehearses $Q(28)$.  We describe this
line in Section~\ref{sec:bg}.

Two independent lines of work are the starting points of this paper.  The
first is a fast CUDA kernel for the Somers bit-parallel depth-first search
(DFS) \cite{somers2002,yao2025}.  It keeps the complete 16-byte state of
every level in shared memory, lays the stack out so that 128-bit accesses
are free of bank conflicts, and keeps the inner loop branch-free.  Its
search space, however, is folded only by one mirror symmetry.  The second
line is the dihedral $D_4$ constellation decomposition of Preu\ss er and
Engelhardt \cite{preusser2017}, implemented for GPUs by the open-source
NQueensFAF project \cite{nqueensfaf}.  It fixes four queens on the board
border and searches one representative of each $D_4$ orbit, which cuts the
search tree by about $1.9\times$ at $N=21$.  The $D_4$ port alone gains only
$1.35\times$ over the int4/PTX solver, because its capture-style kernel runs
at a lower rate per node and gives back much of the algorithmic saving.  The
two ideas are complementary: the smaller search tree and the faster kernel
multiply, and neither line reaches the product on its own.

This paper combines and optimizes them.  We keep the
$D_4$ tree and replace the kernel with a \emph{reload} design: every level
stores its full state, the stack slot is indexed by the path depth, a
five-bit return slot replaces stack compaction, an idempotent guard makes an
eight-way unroll safe, and a preemptible slice scheduler removes warp
lane-tail waste.  The resulting per-node rate is $1.54\times$ that of the
int4/PTX solver.  The combined solver is $2.9\times$ faster on one GPU
($2.2\times$ faster than the $D_4$ port) at $N=21$, and, with block-modulo
load balancing, $3.3\times$ faster on eight GPUs at $N\ge24$.  On eight RTX~5090 GPUs it computes $Q(27)$ in 8.54
days, faster than the previous verification.

For $N=28$ we deployed four independent groups of eight RTX~5090 GPUs (32
GPUs in total), each running one quarter of the search as independent chunked
jobs with the same kernel and preset $R=8$.  The campaign took 25.2
days, from 21 November to 16 December 2026, and produced
\begin{equation*}
Q(28)=\NQXXVIII.
\end{equation*}
This value agrees exactly with the independent color-decomposition
computations \cite{cherepanov2026colorsplit,webb2026pnqueens,salvi2026q30};
it is $10.92$ times $Q(27)$, extending the rising consecutive-ratio trend
(Section~\ref{sec:bg}).  Because color decomposition is substantially faster,
we present the solver as an independent verification and a boundary study of
Somers backtracking rather than a competitive method for larger $N$.  The computation is supported by an end-to-end control
run with the identical binary and campaign configuration ($R=8$, four parts,
four chunks) at $N=26$, which reproduces the known count \NQXXVI, and by exact
agreement of the solver with the published counts for $N\le27$ under their
respective configurations (in particular, a full run on eight GPUs reproduces
$Q(27)$).

\paragraph{Contributions.}
\begin{enumerate}
\item \textbf{A combined $D_4$-constellation and depth-indexed reload solver.}
Building on the 16-byte int4 stack of \cite{yao2025}, the slot index is the
path depth, so the row depends only on $\mathit{top}$ and the state and $J$
loads issue independently; the loop needs no compaction or capture state.
The tree reduction and higher per-node rate multiply to give the measured
single-GPU speedup over int4/PTX, and block-modulo load balancing raises the
eight-GPU speedup above the single-GPU value
(Sections~\ref{sec:d4}--\ref{sec:results}).
\item \textbf{A return-slot encoding and an idempotent guard.}  A five-bit
return slot skips exhausted ancestors in one step, and the idempotent guard
below level zero allows an eight-way unroll with no mid-loop depth check
(Section~\ref{sec:kernel}).
\item \textbf{Preemptible fine-grained scheduling.}  Fixed-size slices and
per-task checkpoints turn warp lane-tail waste into useful work; the scheduler
stays within a few percent of an oracle reorder, and combined with the kernel
changes reduces large-$N$ times on eight GPUs (Section~\ref{sec:sched}).
\item \textbf{An independent GPU computation and verification of $Q(28)$.}
Using a D4-backtracking family different from color decomposition, we compute
$N=28$ on 32 RTX~5090 GPUs, reproduce the known $N=26$ control, and obtain a
value in exact agreement with the independent color-decomposition results
\cite{cherepanov2026colorsplit,webb2026pnqueens,salvi2026q30}
(Section~\ref{sec:results}).
\item \textbf{An occupancy-driven launch model and a design-space study.}
We derive a measured occupancy ladder for the launch configuration and record
design-space lessons (Sections~\ref{sec:sched} and~\ref{sec:lessons}).
\end{enumerate}

\paragraph{Organization.}
Section~\ref{sec:bg} reviews prior work, Section~\ref{sec:d4} derives the
quotient, Sections~\ref{sec:kernel}--\ref{sec:sched} describe the kernel and
scheduler, Section~\ref{sec:results} reports results and validation, and
Section~\ref{sec:lessons} distills the lessons.

\section{Background and Related Work}
\label{sec:bg}

\subsection{Exact counting and known values}

The problem has a long history \cite{bell2009}.  A placement is a
permutation $\pi$ of $\{0,\dots,N-1\}$, where $\pi(r)$ is the column of the
queen in row $r$, such that the values $\pi(r)+r$ and $\pi(r)-r$ are all
distinct.  The associated completion problem is
NP-complete \cite{gent2017}; exact counting is at least as hard, and no
polynomial-time algorithm or closed form is known \cite{bell2009}.  Simkin
proved the asymptotic $Q(N)=\bigl((1+o(1))N e^{-\alpha}\bigr)^{N}$ with
$\alpha=1.942\pm0.003$ \cite{simkin2021}, which implies
$Q(N)/Q(N-1)\approx e^{1-\alpha}N\approx 0.39N$: the ratio rises roughly
linearly with $N$.  Exact values are listed in OEIS A000170 \cite{oeis}; the
last few are shown in Table~\ref{tab:known}.  Consecutive exact counts differ
by a factor of about 8.1 at $N=20\to21$, about 10.5 at $N=26\to27$, about
10.9 at $N=27\to28$, and about 11.3 and 11.7 at $N=28\to29$ and $29\to30$,
matching this trend.  This growth places $Q(28)\approx2.6\times10^{18}$ within a signed 64-bit
integer, whereas $Q(29)$ would exceed it and require a multi-word host
accumulator; the 32-bit search masks remain unchanged for $N\le30$.

\begin{table}[H]
\centering
\caption{Exact solution counts for the recent board sizes (OEIS A000170).}
\label{tab:known}
\small
\begin{tabular}{@{}rr@{}}
\toprule
$N$ & number of solutions \\
\midrule
18 & 666{,}090{,}624 \\
19 & 4{,}968{,}057{,}848 \\
20 & 39{,}029{,}188{,}884 \\
21 & 314{,}666{,}222{,}712 \\
22 & 2{,}691{,}008{,}701{,}644 \\
23 & 24{,}233{,}937{,}684{,}440 \\
24 & 227{,}514{,}171{,}973{,}736 \\
25 & 2{,}207{,}893{,}435{,}808{,}352 \\
26 & 22{,}317{,}699{,}616{,}364{,}044 \\
27 & 234{,}907{,}967{,}154{,}122{,}528 \\
28 & \NQXXVIII \\
29 & 28{,}898{,}919{,}943{,}828{,}158{,}328 \\
30 & 337{,}398{,}182{,}595{,}093{,}939{,}472 \\
\bottomrule
\end{tabular}
\end{table}

\begin{table*}[t]
\centering
\caption{Relationship to the two starting points.  ``Inherited'' items are
cited, not claimed as new.}
\label{tab:delta}
\small
\begin{tabular}{@{}p{0.13\textwidth}p{0.25\textwidth}p{0.19\textwidth}p{0.34\textwidth}@{}}
\toprule
Aspect & int4/PTX \cite{yao2025} & $D_4$ port \cite{nqueensfaf} & This work \\
\midrule
Anchor & one mirror & $D_4$ border & $D_4$ border + CPU presets \\
Stack & 16\,B int4 reload, compacting & 4\,B + capture regs & 16\,B int4 reload, depth-indexed \\
Row & \texttt{start+popc(C)} & explicit \texttt{row} counter & \texttt{start+top-1}; no \textsc{popc} \\
Backtrack & compacting pop & capture restore & 5-bit return slot \\
Guard/unroll & --- & --- & idempotent guard, $\times8$ \\
Scheduling & static block split & static & preemptible queue + slices \\
Multi-GPU & uniform partition & --- & \texttt{blk mod G} + chunks \\
Result & 28.4\,d ($N=27$) & --- & 8.54\,d ($N=27$); 25.2\,d ($N=28$, 32 GPUs) \\
\bottomrule
\end{tabular}
\end{table*}

\subsection{The Somers bit-parallel DFS}

The standard exact-counting kernel is due to Somers \cite{somers2002}.  Three
32-bit masks encode, for the current row, the columns occupied by queens
($C$), the columns attacked by one diagonal family ($D_1$), and the columns
attacked by the other family ($D_2$).  For a free column $p$,
\begin{equation}
C' = C\mid p,\qquad
D_1' = (D_1\mid p)\ll1,\qquad
D_2' = (D_2\mid p)\gg1,
\label{eq:somers}
\end{equation}
and the free columns of the next row are
\begin{equation}
F' = \mathit{last}\;\&\;\neg\,(C'\mid D_1'\mid D_2'\mid J[\mathit{row}+1]),
\label{eq:free}
\end{equation}
where $\mathit{last}=(1\ll N)-1$ and $J[\cdot]$ is a per-row mask supplied by
the constellation decomposition.  Bit $p$ denotes column $N-1-p$; with this
numbering the two shifts advance the two diagonal families by one row.  A
candidate is extracted with $p=F\;\&\;(-F)$, the lowest set bit.

The loop is iterative with an explicit stack.  The memory-lean variant stores
only the placed queen per level (4 bytes) and reconstructs the parent masks by
inverse shifts on backtracking.  Two \emph{capture} registers preserve the
bits that leave the 32-bit word; discarding them produces phantom candidates
on backtracking, so both are load-bearing.  A second classical optimization
notes that the last free row never needs to be pushed: at the second-to-last
row one counts $\mathrm{popc}(F')$ and backtracks immediately
\cite{yao2025}.  In our decomposition the bottom row $N-1$ is always occupied
by the anchored border queen $j$, so the last row the DFS can place is $N-2$
and the count is taken one level above it.  Our kernel keeps the same
bit-parallel recurrence and the same leaf rule; the changes are in how the
state is stored, resumed, and scheduled.

\subsection{GPU N-Queens solvers and DFS stacks}

GPUs fit the problem well: the tree splits into millions of independent
subtrees, the inner loop is 32-bit integer arithmetic, and one thread's state
fits in shared memory.  Zhang et al.\ optimized Somers-style solvers on
graphics processors \cite{zhang2011}; Thouti and Sathe ported the search to
OpenCL and reported a $20\times$ speedup for $N=16$--$21$ \cite{thouti2012};
Pantekis et al.\ developed the DoubleSweep-Light GPU algorithm
\cite{pantekis2024}.  The int4/PTX solver \cite{yao2025}, the previous high-throughput backtracking
GPU solver, uses an iterative Somers DFS with a 16-byte full-state stack per
level and a bank-conflict-free shared-memory layout.

Two properties of the execution model dominate the design.  First, a GPU
thread cannot index the register file dynamically, so a DFS stack lives in
shared memory (local memory is far slower) and its per-thread footprint
limits occupancy.  Second, a warp executes in lockstep, so the slowest lane
determines when it finishes; with independent subtrees this lane-tail waste
is substantial (Section~\ref{sec:sched}).  The main lever is thus the
interaction of stack layout, shared-memory pipeline, and occupancy.

\subsection{The $D_4$ constellation method and the two baselines}

Preu\ss er and Engelhardt introduced the $D_4$ constellation decomposition
\cite{preusser2017}; their FPGA solver maps the column-wise search onto FPGA
carry chains, while the open-source NQueensFAF project implements the
decomposition on GPUs \cite{nqueensfaf}.  The method fixes four queens on the board border,
enumerates one representative per $D_4$ orbit of border configurations, and
multiplies each representative's count by its orbit size.  It reduces the
search work, in principle by up to the group order of eight relative to an
unquotiented enumeration.

We compare three implementations throughout.  The \emph{int4/PTX solver}
\cite{yao2025} is the prior high-throughput kernel with a mirror-only anchor;
the \emph{$D_4$ capture solver} is the port of NQueensFAF, which uses the
border anchor but a capture-style kernel with 4-byte stack entries; and
\emph{our depth-indexed solver} keeps the border anchor and replaces the kernel and
the scheduler with the design of Sections~\ref{sec:kernel} and
\ref{sec:sched}.  The three share the same Somers recurrence, which makes the
work/rate decomposition in Section~\ref{sec:single} meaningful.

A separate line changes the enumeration rather than the backtracking kernel.
On a chessboard, diagonals preserve square color; the even- and odd-square
placements interact only through rows and columns, so one color is tabulated by
row/column sets and matched against the other color's complementary sets.
Cherepanov's ColorSplit \cite{cherepanov2026colorsplit} reports $Q(27)$ in 62
hours and $Q(28)$ in 436 hours on one GPU; Webb's independent implementation
reports $Q(28)$ and $Q(29)$ \cite{webb2026pnqueens}; and Salvi's vectorized
program computes $Q(30)$ and rehearses $Q(28)$ \cite{salvi2026q30}.  These
methods are much faster than backtracking.  Our solver belongs to the
$D_4$-backtracking line and is not competitive with them in GPU-hours; it
provides an independent computation and a detailed GPU kernel and scheduling
study.

We are deliberately conservative about what is claimed as new:
Table~\ref{tab:delta} lists the items inherited from
\cite{yao2025,nqueensfaf} and those added here.

\section{The $D_4$ Quotient and the Constellation Decomposition}
\label{sec:d4}

The $D_4$ decomposition of \cite{preusser2017,nqueensfaf} is the algorithmic
half of our solver.  We review its action on border-queen constellations,
state the orbit-stabilizer structure that the enumeration relies on, and
describe how a representative becomes a GPU task.

\begin{table}[H]
\centering
\caption{The eight elements of $D_4$ acting on the board and on a border
constellation $C=(i,j,k,l)$.  Rows and columns start at the top-left corner.}
\label{tab:d4}
\small
\begin{tabular}{@{}ll@{}}
\toprule
Element & Border tuple $(i,j,k,l)\mapsto(i',j',k',l')$ \\
\midrule
$e$ (identity) & $(i,j,k,l)$ \\
$r$ ($90^\circ$ CW) & $(N-1-k,\;N-1-l,\;j,\;i)$ \\
$r^2$ ($180^\circ$) & $(N-1-j,\;N-1-i,\;N-1-l,\;N-1-k)$ \\
$r^3$ ($270^\circ$ CW) & $(l,\;k,\;N-1-i,\;N-1-j)$ \\
$\sigma_v$ (left-right) & $(N-1-i,\;N-1-j,\;l,\;k)$ \\
$\sigma_h$ (top-bottom) & $(j,\;i,\;N-1-k,\;N-1-l)$ \\
$\sigma_d$ (main diagonal) & $(k,\;l,\;i,\;j)$ \\
$\sigma_a$ (anti-diagonal) & $(N-1-l,\;N-1-k,\;N-1-j,\;N-1-i)$ \\
\bottomrule
\end{tabular}
\end{table}

\subsection{The dihedral action}

Number rows from top to bottom and columns from left to right, both in
$\{0,\dots,N-1\}$.  A \emph{constellation} is a tuple $C=(i,j,k,l)$ of four
border positions: $i$ at $(0,i)$, $j$ at $(N-1,j)$, $k$ at $(k,0)$, and $l$ at
$(l,N-1)$.  It is \emph{legal} if the four queens are distinct and pairwise
non-attacking; when a queen sits in a corner, two symbols denote the same
queen and the corner case is handled separately.

\begin{figure*}[t]
\centering
\includegraphics[width=0.72\textwidth]{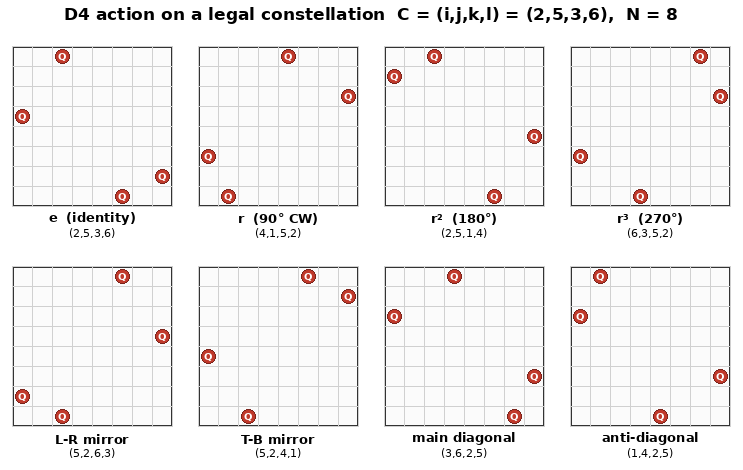}
\caption{The eight elements of $D_4$ acting on a legal constellation
$C=(2,5,3,6)$ for $N=8$.  The tuple below each board is the transformed
$(i,j,k,l)$; for this generic constellation the orbit has size eight.}
\label{fig:d4}
\end{figure*}

The board admits the dihedral group $D_4=\langle r,\sigma\rangle$ of order
eight, generated by the $90^\circ$ clockwise rotation $r(r,c)=(c,N-1-r)$ and
the left-right mirror $\sigma(r,c)=(r,N-1-c)$ \cite{dummit}.
Table~\ref{tab:d4} lists the action on coordinates and on the border tuple;
Figure~\ref{fig:d4} shows the eight images of a concrete constellation.

\subsection{Orbit sizes and symmetry weights}

The enumeration searches one representative per $D_4$ orbit and multiplies its
count by the orbit size.  The orbit-stabilizer theorem gives
$|\mathrm{Orb}(C)|=8/|\mathrm{Stab}(C)|$.  For legal constellations only three
stabilizers occur.

\begin{lemma}
\label{lem:stab}
For every legal constellation $C$, the stabilizer is $\{e\}$,
$\{e,r^2\}$, or $\langle r\rangle$; hence
$|\mathrm{Orb}(C)|\in\{8,4,2\}$.
\end{lemma}

\begin{proof}[Proof sketch]
Rotations follow from Table~\ref{tab:d4}: $r^2$ fixes $C$ iff $i+j=N-1$ and
$k+l=N-1$, and $r$ fixes $C$ iff $C=(a,b,b,a)$ with $a+b=N-1$, in which case
the full rotation subgroup $\langle r\rangle$ fixes it.

For a reflection, no border queen can lie on the reflection axis in a legal
constellation: the only border cells on the axes are the four corners and, for
$\sigma_v,\sigma_h$, the two edge midpoints when $N$ is odd.  Corners are the
corner case; a fixed edge midpoint forces the opposite edge queen into the
same column, a collision.  Using Table~\ref{tab:d4}, $\sigma_v$ fixes $C$
only if $i=N-1-i$, $j=N-1-j$ (top and bottom queens in the central column) and
$k=l$ (same row); $\sigma_h$ requires $i=j$ (same column) and
$k=N-1-k$, $l=N-1-l$; either is a collision.  For $\sigma_d$, fixedness
requires $i=k$ and $j=l$, putting the top queen $(0,i)$ and the left queen
$(i,0)$ on the anti-diagonal $r+c=i$; for $\sigma_a$, it requires
$i+l=N-1$ and $j+k=N-1$, putting the top queen $(0,i)$ and the right queen
$(l,N-1)$ on the main diagonal $r-c=-i$.  Thus no reflection fixes a legal
constellation.  In the corner case, fixedness under the remaining diagonal
reflection forces $i=k$ and again places the top and left queens on the same
anti-diagonal; the stabilizer is trivial.
\end{proof}

We verified the lemma and the weights by exhaustively enumerating every legal
border tuple for $N=6,\dots,14$ (12{,}372 tuples at $N=14$); in every case the
orbit size equals the multiplier used by the enumeration.  The three cases and
their weights are summarized in Table~\ref{tab:weights}, and the final count
is
\begin{equation}
\mathrm{Total}(N)=\sum_{C\in\mathcal{R}} w(C)\,f(C),
\label{eq:weighted}
\end{equation}
where $\mathcal{R}$ is the set of orbit representatives, $w(C)$ is the orbit
size, and $f(C)$ is the number of completions returned by the GPU.

\begin{table}[H]
\centering
\caption{Symmetry cases and multipliers.  The weight is the orbit size, i.e.\
the number of distinct constellations represented by the enumerated one.}
\label{tab:weights}
\small
\begin{tabular}{@{}llc@{}}
\toprule
Case & Condition & Weight \\
\midrule
generic & none & 8 \\
$180^\circ$ symmetric & $i+j=N-1$ and $k+l=N-1$ & 4 \\
$90^\circ$ symmetric & $(i,j,k,l)=(a,b,b,a)$, $a+b=N-1$ & 2 \\
\bottomrule
\end{tabular}
\end{table}

\subsection{Canonical enumeration}

The generator emits exactly one representative per orbit.  In the no-corner
case it loops over $j\in[1,\lceil N/2\rceil)$, $l\in[j+1,N-2]$,
$k\in[1,N-j-2]$, and $i\in[j+1,N-2]$, skips $i=k$ and $i=N-1-l$, and finishes
with a rotation test.  The bounds remove the four mirror images:
$j<\lceil N/2\rceil$ removes $\sigma_v$, $l>j$ removes $\sigma_d$, $i>j$
removes $\sigma_h$, and $k\le N-j-2$ removes $\sigma_a$ while also excluding
the bottom-left diagonal attack; the remaining inequalities exclude the other
border attacks, and the rotation test removes the three remaining rotations
$r,r^2,r^3$.  Every orbit therefore appears exactly once.  In the corner case
the bottom-right corner is fixed ($j=l=N-1$); the four rotations move it to
the four corners and the main-diagonal reflection is removed by restricting
to $i>k$.  The border tuple is packed into 20 bits and the start row of the preset
expansion occupies the 12 high bits of the same 32-bit word, so the
representation supports $N\le32$.

\subsection{From a representative to GPU tasks}

\begin{figure*}[t]
\centering
\includegraphics[width=0.80\textwidth]{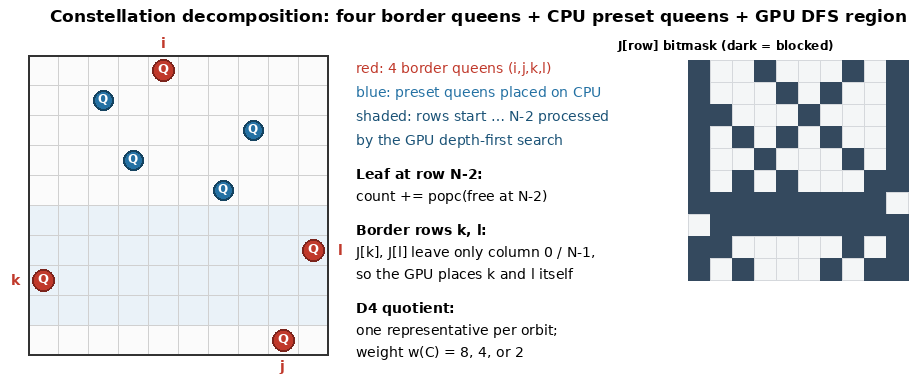}
\caption{Constellation decomposition.  Red: border queens $(i,j,k,l)$;
blue: CPU presets; shaded: GPU rows $\mathit{start}$ through $N-2$.
Right: the per-row mask $J$ (dark = blocked); $J[k]$ and $J[l]$ leave only
column~0 and column~$N-1$ free.}
\label{fig:constellation}
\end{figure*}

For each representative the CPU places $R-4$ \emph{preset} queens in rows
$1,2,\dots$, skipping the border rows $k$ and $l$, so that $R$ queens are
fixed in total (four border queens plus the presets).  When this total reaches
$R$, the current Somers state $(\mathit{ld},\mathit{rd},\mathit{col})$ and
the next row $\mathit{start}$ are emitted as one GPU subproblem.  This
pre-placement is itself a Somers search, but it runs on the CPU (141.8M
subproblems are generated in 4.7\,s at $N=26$) and has two effects: it shrinks
each GPU tree and it multiplies the number of independent tasks.  For
the production sizes, $R=6$ for $N=20$--21 and $R=7$ for $22\le N\le27$;
the reasons are measured in Section~\ref{sec:results}.  For the $N=28$ campaign
we used $R=8$: it makes the kernel about 4--7\% faster than $R=7$, at the cost
of 8--13$\times$ more host-side constellations and a larger checkpoint, which
the four-way chunking keeps at about 9.8\,GB per GPU.  The trade-off is
explicit: more presets make each GPU task smaller but increase the host
enumeration and the checkpoint memory.

The four border queens contribute eight diagonals.  Four are already active at
row~1 (the two downward diagonals of $i$, the upward diagonal of $k$, and the
upward diagonal of $l$); they are folded into the initial
$\mathit{ld}/\mathit{rd}$ masks and propagate by the normal shifts.  The other
four (the two upward diagonals of $j$, the downward diagonal of $k$, and the
downward diagonal of $l$) are active only in the lower part of the board; they
are precomputed row by row into a table $J[0..N-1]$.  Two rows are special:
$J[k]=\neg L$ and $J[l]=\neg 1$, where $L=1\ll(N-1)$ and bit $p$ denotes
column $N-1-p$.  This leaves exactly one free column on row $k$ (column~0)
and on row $l$ (column $N-1$), so the GPU places the border queen itself with
the ordinary Somers update; no branch on $k$ or $l$ is needed in the hot loop.
The initial column mask reserves both border columns during the CPU preset
expansion; at task setup the two bits (and the diagonal bit that would
otherwise block the border queen's own cell) are cleared, so the GPU is free
to place $k$ and $l$ at their rows.
Figure~\ref{fig:constellation} illustrates the decomposition and the mask.

Constellations are sorted by the triple $(j,k,l)$; all tasks in a block share
the triple and therefore the table $J$, which is loaded into shared memory
once per block.  Groups are padded to a multiple of the block's task capacity
with pseudo-constellations (start row 69), so no block straddles two groups.
The padding waste is below 2\% for $N\ge24$ and about 8.6\% at $N=20$, where
the block capacity is large relative to the group sizes.  The sort is stable
and keeps every $(j,k,l)$ group in consecutive blocks; block assignment is
deterministic and independent of host memory layout, and the block is the unit
used by the block-modulo multi-GPU deployment of Section~\ref{sec:deploy}.

\subsection{How much work the quotient removes}

$D_4$ has eight elements, so no symmetry-folding method can gain more than
$8\times$.  The border anchor claims the entire quotient; the mirror-only
anchor of the int4/PTX solver claims the order-two mirror subgroup, so the
border anchor has four times fewer top-level subtrees.  The total tree,
however, is only about $1.9\times$ smaller at $N=21$, because the deep levels
below the anchors are shared and dominate the node count.  The $D_4$
decomposition therefore buys less than the full group order in work.  The
remaining lever is the per-node rate, which is the subject of
Section~\ref{sec:kernel}.

\begin{table}[H]
\centering
\caption{Notation used in Sections~\ref{sec:kernel}--\ref{sec:sched}.}
\label{tab:notation}
\small
\begin{tabular}{@{}ll@{}}
\toprule
Symbol & Meaning \\
\midrule
$N$ & board size \\
$s$ & task start row \\
$d$, $\mathit{top}$ & slot index; live entries (state at $\mathit{top}-1$) \\
$\mathit{leaf\_top}$ & $N-s-2$; the child row is $N-2$ \\
$S$ & exact maximum slots per lane \\
$L_6/L_7/L_8$ & levels incl.\ guard ($N-4$ / $N-5$ / $N-6$) \\
$R$ (r6/r7/r8) & total fixed queens ($4$ border $+$ $R-4$ presets) \\
$K$ & task-pool depth per lane \\
$\mathit{slice}$ & iterations per trip \\
$\mathit{wpb}$ & warps per block ($\mathit{block\_size}/32$) \\
$\mathit{ret}$ & return slot (five bits) \\
$J$ & per-row border mask \\
\bottomrule
\end{tabular}
\end{table}

\section{The Reload DFS Kernel}
\label{sec:kernel}

\paragraph{Three key ideas.}
The kernel rests on three ideas.  (i) \emph{Unconditional reload}: every slot
holds the full 16-byte state and the loop reloads it on every iteration, so
the hot loop is one flat basic block, without the extra backtracking state
that a compacting stack needs.  (ii) \emph{Depth-indexed stack with a return
slot}: the slot index is the path depth, so the row is a function of
$\mathit{top}$; a five-bit return slot replaces compaction and skips exhausted
ancestors in one pop.  (iii) \emph{Idempotent guard and eight-way unroll}: the
guard below level zero is a fixed point, so the unrolled body needs no
mid-loop $\mathit{top}$ check and the code stays branch-free.  The first idea
is inherited from \cite{yao2025}; the second and third are new.
Table~\ref{tab:notation} collects the notation used in this and the next
section.

\begin{figure*}[t]
\centering
\includegraphics[width=0.9\textwidth]{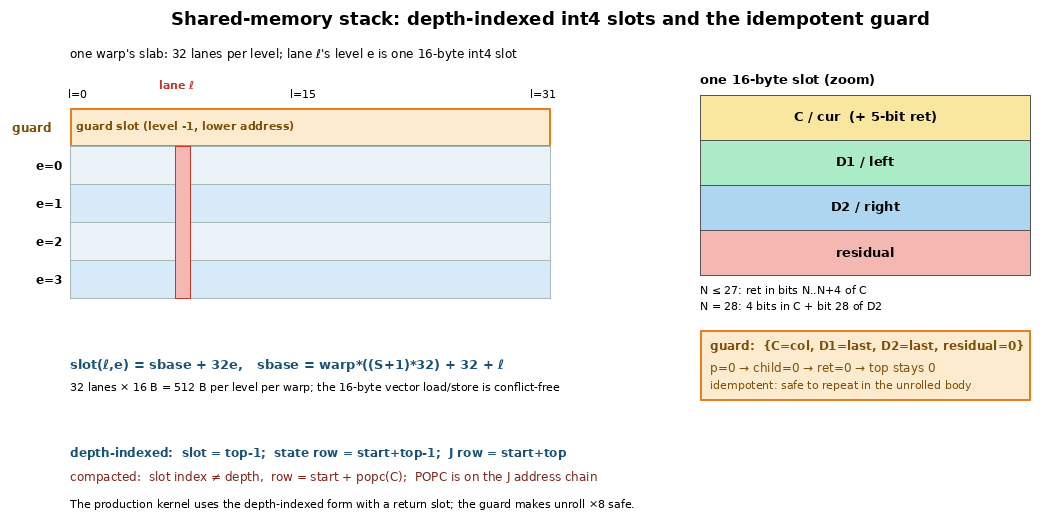}
\caption{Shared-memory stack layout.  Lane $\ell$'s level $d$ is at
$\mathit{sbase}+32d$; the guard slot is at $\mathit{sbase}-32$ (lower
address, drawn at the top).  A slot's four fields are consecutive 32-bit
words.  Bottom: depth-indexed (slot $=\mathit{top}-1$, state row
$=\mathit{start}+\mathit{top}-1$, $J$ row $=\mathit{start}+\mathit{top}$)
vs.\ compacted (row requires \textsc{popc}).}
\label{fig:stack}
\end{figure*}

\subsection{Design space: capture, reload, and register residency}

Three families of DFS kernels were implemented and measured on the same
constellation tree.  The classical \emph{capture} kernel stores one 32-bit
queen per level and rebuilds the parent masks by inverse shifts; two small
registers keep the bits that leave the 32-bit word so that backtracking is
exact.  It uses little shared memory, but its ALU pipe runs at 75\% and its
active-lane fraction is only 36\% on Nsight Compute.  The \emph{reload} kernel
builds on the 16-byte int4 stack of \cite{yao2025} and reloads the parent on
every iteration; it needs no capture state.  The rest of this section removes compaction and adds the return slot and
guard.  The \emph{register-carried}
variants keep the state in registers and touch shared memory only on push and
pop.  Table~\ref{tab:designs} summarizes the outcome.

\begin{table}[t]
\centering
\caption{DFS kernel families on the same tree (single RTX~4090; baseline:
4\,B capture).  The reload form (compacting int4 \cite{yao2025}) is the
starting point; the depth-indexed variant (Table~\ref{tab:waterfall}) is the
production design; register-carried variants lose despite moving less data.}
\label{tab:designs}
\small
\begin{tabular}{@{}lcc@{}}
\toprule
Design & Stack/level & Measured \\
\midrule
capture & 4\,B & baseline \\
reload & 16\,B & $12$--$13\%$ faster \\
register-carried & 16\,B & $18$--$82\%$ slower \\
delta stack & 8\,B & $1.3$--$2.3\times$ slower \\
\bottomrule
\end{tabular}
\vspace{-2\baselineskip}
\end{table}

The reload form wins although it moves four times as many shared-memory
bytes per level.  The reason is instruction scheduling.  The reload loop is a
single flat basic block with unconditional loads and stores, which the
compiler schedules well.  Every register-carried variant introduces a
conditional load or store, or a two-way branch between ``stay'' and
``descend''; the compiler responds with branches and reconvergence
(\textsc{bssy}/\textsc{bsync}) rather than predication.  Five independent
register-carried designs lost by 18--82\% (Table~\ref{tab:designs}), and other
conditional-access variants lose more than an order of magnitude in the
worst case (Section~\ref{sec:lessons}).  We therefore treat the unconditional reload form
as the design point and spend the rest of the kernel budget on reducing its
critical path.

\subsection{State, recurrence, and leaf counting}

A stack slot $d\in[0,\mathit{top})$ stores
\begin{equation}
(C,\;D_1,\;D_2,\;r),
\end{equation}
where $C$ is the column mask, $D_1,D_2$ are the two diagonal masks, and $r$
is the residual set of candidates at that level.  Slot $d$ belongs to board
row $s+d$, where $s$ is the task's start row, and \emph{top} is the number of
live entries, so the current slot is $\mathit{top}-1$.  The entry is 16 bytes
and is stored as an \texttt{int4}.  We also define
$\mathit{leaf\_top}=N-s-2$ and $\mathit{jrow}(\mathit{top})=J[s+\mathit{top}]$,
the border mask for the child row.  Both the current slot and the child row
are functions of $\mathit{top}$ alone; this identity is the key to the
depth-indexed stack below.

One trip of the hot loop consumes one candidate:
\begin{align}
p &= r\;\&\;(-r), \label{eq:p}\\
r &\leftarrow r-p, \label{eq:r}\\
C' &= C\mid p, \quad
D_1' = (D_1\mid p)\ll1, \quad
D_2' = (D_2\mid p)\gg1, \\
F' &= \mathit{last}\;\&\;\neg\,(C'\mid D_1'\mid D_2'\mid
\mathit{jrow}(\mathit{top})).
\label{eq:child}
\end{align}
The parent's residual is written back before the child is formed, so a later
return to the same level sees the remaining siblings.  If
$\mathit{top}=\mathit{leaf\_top}$, the child row is $N-2$; row $N-1$ is the
anchored border queen $j$, so each surviving candidate at $N-2$ completes a
board.  The number of solutions below this node is therefore exactly
$\mathrm{popc}(F')$, and
$\mathit{solutions}\mathrel{+}=\mathrm{popc}(F')$.  The leaf level is never
pushed.  If $F'=0$ the node is a dead end and the same expression adds zero,
so no separate branch is required.  A dead root returns zero immediately, and
a task whose start row is already $N-2$ is counted directly by
$\mathrm{popc}(F')$.  The column mask is restricted to $N$ bits and its two
border-column bits are cleared at task initialization; this is not cosmetic,
because it both lets the GPU place the border queens $k$ and $l$ and frees the
high bits of $C$ for the return-slot encoding.

\begin{table*}[t]
\centering
\caption{Worked example of push/pop and return slots on an $N=8$ task.  Only
$\mathit{top}$ and $\mathit{ret}$ are shown; the masks are abstracted into
candidate sets.}
\label{tab:example}
\small
\begin{tabular}{@{}p{0.05\textwidth}p{0.50\textwidth}p{0.07\textwidth}p{0.30\textwidth}@{}}
\toprule
Step & Event & $\mathit{top}$ & $\mathit{ret}$ / action \\
\midrule
0 & root, residual $\{p_1,p_2\}$ & 1 & 0 \\
1 & consume $p_1$, push $C_1$; parent still has $p_2$ & 2 & 1 (parent live) \\
2 & $C_1$ exhausted after one candidate, push $C_2$ & 3 & 1 (inherits $C_1$) \\
3 & $C_2$ is a dead end; pop & 1 & $\mathit{ret}=1$ skips slot 1 \\
4 & root consumes $p_2$, push $C_3$; root exhausted & 2 & 0 (parent exhausted) \\
5 & $C_3$ is a dead end; pop & 0 & $\mathit{ret}=0$ ends the search \\
\bottomrule
\end{tabular}
\end{table*}

\subsection{The shared-memory stack and bank behavior}

Let $S$ be the exact maximum number of stack slots for the task family and let
$w$ be the warp index.  Each warp owns a contiguous slab of $(S+1)\cdot32$
\texttt{int4} slots: one guard slot per lane followed by $S$ levels.  Lane $\ell$'s
level $d$ is at
\begin{equation}
\mathit{sbase}=\bigl(w\,(S+1)\cdot32\bigr)+32+\ell,
\qquad
\mathit{slot}=\mathit{sbase}+32d.
\label{eq:sbase}
\end{equation}
In 4-byte words the four fields of a slot are consecutive, so field
$k\in\{0,1,2,3\}$ of lane $\ell$ occupies bank $(4\ell+k)\bmod32$ up to a
constant offset.  A 16-byte vector transaction splits a warp into groups of
eight lanes; each group covers all 32 banks exactly once, so the vector load
and store are conflict-free for every depth.  Figure~\ref{fig:stack} shows
the layout.

The one exception is the scalar 4-byte write of the residual field.  All 32
lanes write the \texttt{.w} word of their slots, whose bank is
$(4\ell+3)\bmod32$; lanes $0,8,16,24$ collide, giving a four-way conflict.
Nsight Compute counted $74.2\times10^9$ such conflicts at $N=20$.  A
structure-of-arrays layout removes the conflict (a separate 4-byte residual
array at bank $\ell$, and 12-byte state triples at bank $3\ell$), but it adds
three loads and three stores per push and was 26\% slower.  The conflict is
therefore deliberate: it costs less than the instructions needed to remove
it.  This is a recurring pattern: the kernel is close enough to the shared
memory throughput limit that saving bytes is not the objective; saving
instructions is.

The stack depth is exact.  Because the leaf level is never pushed,
\begin{equation}
S=\max_{\text{real tasks}}\bigl((N-2)-\mathit{start}\bigr),
\label{eq:maxd}
\end{equation}
and one guard slot per lane is added below level zero.  Using the exact $S$ instead of
a conservative $N$ reduces shared memory by about 20\% at large $N$ and can
cross a resident-block threshold; at $N=22$ it changed five resident blocks
from four and alone gave a 16\% speedup.

\subsection{Depth-indexed stack, return slot, and the idempotent guard}

\paragraph{Why compaction hurts.}
A conventional stack compacts on backtrack: when a level is exhausted, the
next child overwrites the exhausted parent's slot, so the slot index no
longer equals the path depth.  The row is then $\mathit{start}+\mathrm{popc}(C)$,
and the \textsc{popc} depends on the state just loaded from shared memory.
The state load, the \textsc{popc} (population count), and the border-table load
form a serial chain \textsc{lds} (shared-memory load) $\rightarrow$ \textsc{popc}
$\rightarrow$ \textsc{lds}, which Nsight
Compute identified as the top stall site.  If the slot is
$\mathit{top}-1$, the current row is $s+\mathit{top}-1$ and the child/J row is
$s+\mathit{top}$; both depend on $\mathit{top}$ alone, so the state load and
the $J$ load issue back-to-back and independently.

\paragraph{The return slot.}
Without compaction, a level that is exhausted but still pushes a child
consumes an extra slot and an extra trip.  We remove that cost with a
\emph{return slot} stored in each entry.  Let $\mathit{ret}$ be the value that
$\mathit{top}$ should take when this entry is exhausted.  On a push,
\begin{equation}
\mathit{nret}=
\begin{cases}
\mathit{ret}, & \text{parent exhausted},\\
\mathit{top}, & \text{parent still has siblings},
\end{cases}
\label{eq:nret}
\end{equation}
and the child is stored with $\mathit{nret}$; on a pop,
$\mathit{top}\leftarrow\mathit{ret}$.  In the second case the parent slot is
$\mathit{top}-1$, so restoring $\mathit{top}$ resumes the parent directly.
The child of an exhausted parent inherits the grandparent's return slot, so
one pop skips the whole chain of dead ancestors.  The root's return slot is
zero, so an exhausted root ends the search.  For $N\le27$, five bits suffice
and are packed into the high bits of $C$; for $N=28$, $C$ has only four spare
bits and the fifth is stored in bit~28 of $D_2$.  The \texttt{if constexpr}
split is compiled once per $N$, so the hot loop has no runtime $N$ test.

\paragraph{Invariant.}
By induction, $\mathit{ret}$ is always the value of $\mathit{top}$ that
resumes the next live level after the entry is exhausted; the root stores
$\mathit{ret}=0$ and the guard inherits this value with an identity body.

Table~\ref{tab:example} walks through a small $N=8$ task.  The root has two
candidates.  After the first child is pushed, its subtree is exhausted and a
second child is pushed; when that child is a dead end, one pop sets
$\mathit{top}$ back to 1, skipping the exhausted child.  After the root's
second candidate, the pushed child stores $\mathit{ret}=0$, so the next pop
ends the search.  Any remaining unrolled trips execute the guard at
$\mathit{top}=0$ and are harmless.

\paragraph{The guard and unrolling.}
Below level zero each lane has a guard slot initialized to
$(C,D_1,D_2,r)=(\mathit{col},\mathit{last},\mathit{last},0)$.  If a lane
finishes its task while other lanes in the warp are still running, the
unrolled body may execute again at $\mathit{top}=0$.  The guard gives $p=0$,
$r'=0$, $C'=C$, $D_1'=D_2'=\mathit{last}$, $F'=0$, and $\mathit{ret}=0$, so
$\mathit{top}$ stays zero.  The guard body is idempotent: executing it any
number of times has no effect and never reads out of bounds.  This is what
makes an eight-way unroll safe without a mid-loop \texttt{top} check; before
the return-slot encoding the guard decremented \texttt{top}, and a third body
would have read a negative slot.  The loop budget is counted in groups of
eight; the production slice is 16384 iterations.  Unroll~$\times8$ amortizes
the back-edge and the loop bookkeeping; measured gains are 3.5\%, 7.2\%, and
8.3\% at $N=20,21,22$, while $\times16$ is 0.5\% worse because of code
pressure.

Algorithm~\ref{alg:reload} gives one trip; here \texttt{unpack} and
\texttt{pack\_state} denote the $N\le27$ and $N=28$ return-field layouts
described above.  The production loop contains eight textual copies and no
branch around the body; the loop form in the algorithm is for readability
only.

\begin{algorithm}[t]
\caption{One reload trip (one candidate) for the state in slot
$\mathit{top}-1$; the child row is $\mathit{start}+\mathit{top}$.}
\label{alg:reload}
\begin{algorithmic}[1]
\STATE $e\gets \mathrm{stk}[\mathit{sbase}+(\mathit{top}-1)\cdot32]$
\STATE $(C,D_1,D_2,r,\mathit{ret})\gets\mathrm{unpack}(e)$
\STATE $\mathit{jrow}\gets J[\mathit{start}+\mathit{top}]$
\STATE $p\gets r\;\&\;(-r)$;\quad $r\gets r-p$;\quad
       $\mathrm{stk}[\mathit{sbase}+(\mathit{top}-1)\cdot32].r\gets r$
\STATE $\mathit{exhausted}\gets(r=0)$
\STATE $C\gets C\mid p$;\quad $D_1\gets(D_1\mid p)\ll1$;\quad
       $D_2\gets(D_2\mid p)\gg1$
\STATE $\mathit{occ}\gets C\mid D_1\mid D_2$;\quad
       $\mathit{child}\gets\mathit{last}\;\&\;\neg(\mathit{occ}\mid\mathit{jrow})$
\IF{$\mathit{top}=\mathit{leaf\_top}$ \textbf{or} $\mathit{child}=0$}
  \STATE $\mathit{solutions}\mathrel{+}=\mathrm{popc}(\mathit{child})$
  \IF{$\mathit{exhausted}$} \STATE $\mathit{top}\gets\mathit{ret}$ \ENDIF
\ELSE
  \STATE $\mathit{nret}\gets\mathit{exhausted}\;?\;\mathit{ret}:\mathit{top}$
  \STATE $\mathrm{stk}[\mathit{sbase}+\mathit{top}\cdot32]\gets
         \mathrm{pack\_state}(C,D_1,D_2,child,\mathit{nret})$
  \STATE $\mathit{top}\gets\mathit{top}+1$
\ENDIF
\end{algorithmic}
\end{algorithm}

\subsection{Instruction-level code generation}

The hot loop is deliberately flat and branch-free.  Candidate extraction and
the residual update are two integer instructions; the mask combinations use two
\texttt{lop3.b32} instructions, one for $C\mid D_1\mid D_2$ and one for
$\mathit{last}\;\&\;\neg(\mathit{occ}\mid\mathit{jrow})$, whose predicate also
answers the \texttt{child=0} test; \textsc{popc} appears only in the leaf count
outside the address chain.  The compiled body is 23--27 SASS instructions
depending on the $N$ instantiation, with no spills; stack addresses use byte
offsets ($\mathit{sp}+\mathit{top}\cdot512$), the pushed child reuses the
current slot address with an immediate offset, and the next top is selected
before packing.  The right-diagonal update uses a logical shift (SASS
\textsc{shf}) rather than a high multiply, since the multiplier pipe is the
scarcer resource after the address and select rewrites.  The kernel is
templated on $N$ with \texttt{if constexpr} for the $N=28$ layout, and carries
\texttt{\_\_launch\_bounds\_\_(128)} without a minimum-block hint because
occupancy is shared-memory-bound.  Any conditional shared-memory access,
multi-way branch, or inner loop in the body costs 33--48\% by forcing branches
and reconvergence instead of predication; inline PTX for the whole loop is
also slower (7\%).

\section{Preemptible Scheduling, Occupancy, and Multi-GPU Deployment}
\label{sec:sched}

\subsection{The lane-tail problem}

A warp executes in lockstep, so it runs until its slowest lane finishes.  On
this workload the per-subproblem iteration counts have a warp-level max/mean
ratio of 1.52 at $N=20$: a warp does about 52\% more work than the average
lane.  The waste is real, but no cheap predictor of subtree size exists.
Sorting by the start row, by the first-row expansion, or by deeper frontier
counts recovers at most 2.6\% of the lane-tail waste; an oracle reorder by the
true iteration counts gives a 32.1\% reduction, which is the ceiling but is
not implementable without running the search first.

\subsection{Slice, checkpoint, and re-enqueue}

We capture most of the oracle gain with preemption, implemented as
cooperative task-level checkpoints at slice boundaries rather than hardware
preemption.  Each block owns
$\mathit{block\_size}\cdot K$ constellations of one $(j,k,l)$ group, held in
a per-block FIFO ring in global memory.  Every round, each lane atomically
pops one task, restores its checkpoint (or initializes the root), runs a fixed
budget of \texttt{slice} iterations on its private shared-memory slab, and, if
unfinished, writes the live stack, the partial solution count, and the depth
back to global memory and re-enqueues the task.  Two
\texttt{\_\_syncthreads()} per round order the enqueues and the queue-head
update.  The loop exits uniformly when the pool is empty; every lane executes
the same number of barriers.

Algorithm~\ref{alg:queue} gives the protocol.  A checkpoint stores the live
stack, the partial solution count, and the stack depth; its size is
$\mathit{cnt}\cdot S\cdot16$ bytes, where $\mathit{cnt}$ is the number of
constellations.  At $N=26$ with preset~7 this is about 6.3\,GB per GPU on
eight cards, but about 50\,GB on a single GPU, which exceeds a 24\,GB card.
Single-GPU runs at $N\ge26$ are therefore infeasible without chunking; the
multi-GPU path is the production path for the large cases.

\begin{algorithm}[t]
\caption{Preemptible slice-based DFS (per block).}
\label{alg:queue}
\begin{algorithmic}[1]
\STATE initialize the queue with the block's real constellations;
       write 0 for pseudo-constellations
\FOR{$\mathit{round}=1,2,\dots$}
  \STATE \texttt{\_\_syncthreads()} \COMMENT{previous round visible}
  \STATE $\mathit{cnt}\gets\mathit{qtail}-\mathit{qhead}$
  \IF{$\mathit{cnt}=0$} \STATE \textbf{break} \ENDIF
  \STATE $\mathit{take}\gets\mathrm{atomicAdd}(\mathit{qpop},1)$
  \STATE $\mathit{task}\gets(\mathit{take}<\mathit{cnt})\;?\;
         q[(\mathit{qhead}+\mathit{take})\bmod(2\mathit{cap})]\;:\;-1$
  \IF{$\mathit{task}\ge0$}
    \STATE restore the checkpoint or initialize the root;
           run \texttt{slice} iterations on the private slab
    \STATE if finished, write the result; otherwise write the checkpoint and
           mark it for re-enqueue
  \ENDIF
  \STATE \texttt{\_\_syncthreads()} \COMMENT{all claims and slices done}
  \IF{$\mathit{task}\ge0$ and unfinished}
    \STATE $q[\mathrm{atomicAdd}(\mathit{qtail},1)\bmod(2\mathit{cap})]\gets\mathit{task}$
  \ENDIF
  \IF{$\mathit{lid}=0$}
    \STATE $\mathit{used}\gets\min(\mathit{qpop},\mathit{cnt})$;\quad
           $\mathit{qhead}\mathrel{+}=\mathit{used}$;\quad $\mathit{qpop}\gets0$
  \ENDIF
\ENDFOR
\end{algorithmic}
\end{algorithm}

The pool must stay deeper than the number of resident lanes, otherwise late
lanes starve as tasks complete.  With a pool of only $\mathit{block\_size}$
tasks, the last tasks run almost serially and the kernel is 12\% slower than
the baseline.  $K=6$ is sufficient for preset~6; preset~7 produces 8--10$\times$
smaller tasks, so $K=16$ shortens the drain tail (measured at $N=22$:
$K=4,6,8,12,16,24,32$ give 98.5, 95.8, 95.1, 94.4, 93.4, 93.8, 93.9\,s).  The
slice budget is flat between 8192 and 32768; 16384 is the production value.
With these settings the scheduler is within 5\% of the oracle reorder at
$N=20$ and captures 26.3\%, 21.3\%, and 25.8\% at $N=20,21,22$ on one GPU;
on eight RTX~5090 GPUs the combined scheduling and kernel changes reduce the
large-$N$ times by 32--39\%.

\subsection{Occupancy model and the launch ladder}

The shared memory per block is
\begin{equation}
\mathit{smem}(\mathit{wpb},L)=\mathit{wpb}\cdot L\cdot512+1024
\ \text{bytes},
\label{eq:smem}
\end{equation}
where $\mathit{wpb}=\mathit{block\_size}/32$ is the number of warps per block,
$L$ is the number of levels including the guard ($L=N-4$ for preset~6,
$L=N-5$ for preset~7, $L=N-6$ for preset~8), and 1024 bytes is the fixed
per-block overhead.  For the $N=28$ campaign with preset~8, 64-thread blocks
have $L_8=22$ and use $2\cdot22\cdot512+1024=23{,}552$ bytes, so four blocks
(8 warps) fit per SM.  The
measured usable shared memory is about 99--100\,KB per SM on both RTX~4090 and
RTX~5090, so
\begin{equation}
\mathit{warps/SM}=
\left\lfloor
\frac{101376}{\mathit{wpb}\cdot L\cdot512+1024}
\right\rfloor\cdot\mathit{wpb}.
\label{eq:occ}
\end{equation}
The vendor documentation's 128\,KB on Blackwell is the combined L1/shared
capacity \cite{nvidia_cuda}; the usable shared memory is 100\,KB.  An earlier
estimate based on
128\,KB predicted 10--11 warps at $N=26$ and a 19--21\,h run; the measured
hardware gives nine warps and a 26--30\,h run before the kernel improvements
of this paper.

\begin{table}[t]
\centering
\caption{Measured occupancy ladder and production block sizes.  $L_6/L_7/L_8$
are the levels including the guard; warps/SM are for the chosen block size.
Preset~8 is used only for the $N=28$ campaign (block 64, 8 warps).}
\label{tab:occ}
\small
\begin{tabular}{@{}rccccc@{}}
\toprule
$N$ & $L_6/L_7/L_8$ & block$_6$ & warps$_6$ & block$_7$ & warps$_7$ \\
\midrule
20 & 16/15/14 & 128 & 12 & 128 & 12 \\
21 & 17/16/15 & 32  & 10 & 128 & 12 \\
22 & 18/17/16 & 64  & 10 & 64  & 10 \\
23 & 19/18/17 & 32  & 9  & 64  & 10 \\
24 & 20/19/18 & 32  & 8  & 32  & 9  \\
25 & 21/20/19 & 32  & 8  & 96  & 9  \\
26 & 22/21/20 & 32  & 8  & 96  & 9  \\
27 & 23/22/21 & 32  & 7  & 32  & 8  \\
28 & 24/23/22 & 128 & 8  & 64  & 8  \\
\bottomrule
\end{tabular}
\end{table}

Table~\ref{tab:occ} gives the resulting ladder and the production block size.
The table is non-monotonic in $N$: at $N=23$ with preset~7, a two-warp block
(size 64) fits five blocks and therefore ten warps, while a one-warp block
fits nine; the larger block wins by 7.0\%.  At $N=21$ with preset~7, a
four-warp block fits three blocks and reaches 12 warps, versus 10 for a
one-warp block; this is the largest single launch-table win (4--6\%).  At
$N=28$ with preset~6, a two-warp block fits only six warps, but a four-warp
block fits eight; the production table uses 128 for preset~6 and 64 for
preset~7.  These flips are residency steps, not noise, and they explain why
per-$N$ measurement is mandatory.  Three-warp blocks at $N=25$ and $N=26$
amortize the 1\,KB per-block overhead over three warps: they fit three blocks
per SM, i.e.\ nine warps, instead of eight one-warp blocks.  The coupling
cost---all three warps must reach the barrier together---was measured on an
$N=22$ proxy at nine warps: three-warp blocks take 104.6\,s versus 108.4\,s
for eight independent warps, a net 3.5\% gain.

The value of a warp is measured directly by over-allocating shared memory to
force lower residency.  On the final kernel, adding a resident warp is worth
about 3--4\% in the 8--12 warp range: at $N=20$, 11 warps are 3.5--4\% slower
than 12, and at $N=21$, 10 warps are 6--8\% slower than 12.  Earlier kernels
with a longer dependency chain showed 6--10\% per warp.  The exact stack fixes
the warp count: relative to the 12-warp peak, $N=26$ runs at nine warps (about
10\% extra time) and $N=27$--28 at eight warps (about 13\% extra).  This is
the structural cost of the 16-byte exact-depth stack, not a tuning miss;
Section~\ref{sec:lessons} explains why the alternatives that would buy warps
lose more than they gain.

\subsection{Multi-GPU deployment}
\label{sec:deploy}

The distribution unit is the block, not the constellation: block $\mathit{blk}$
is assigned to GPU $\mathit{blk}\bmod G$, each GPU compacts its blocks into a
contiguous range, and each block carries one $J$ table and one queue.  Because
sorting groups equal $(j,k,l)$ triples into contiguous blocks, modulo
assignment interleaves these groups across cards; the per-GPU constellation
counts differ by less than 1\%, and the preemptible queue absorbs the residual
imbalance.  Checkpoint and queue arrays are local to each GPU; final counts
are reduced on the host with the symmetry weights.

For long runs, a part's contiguous block list is split into chunks that run as
independent jobs and write separate 64-bit partial sums; completed chunks are
never recomputed.  The $N=28$ campaign configuration and measured chunk
behavior are reported in Section~\ref{sec:n28}.

\section{Experimental Results}
\label{sec:results}

\subsection{Hardware and methodology}

We use two GPUs: an RTX~4090 (Ada, 128 SMs) and an RTX~5090 (Blackwell,
170 SMs); both have 100\,KB usable shared memory per SM, as discussed in
Section~\ref{sec:sched}.  The kernel is compiled for the native architecture
(\texttt{sm\_89}, \texttt{sm\_120}) and uses CUDA C++,
\texttt{lop3}/\texttt{popc}, and shared memory.

Unless stated otherwise, multi-GPU times are end-to-end wall-clock times:
constellation generation, preset expansion, sorting and padding, host-to-device
copies, the kernel, and the final weighted reduction.  Single-GPU comparisons
use the kernel-only time; for all three implementations these are also the
fastest of repeated runs.  For the baseline implementations, multi-GPU timings
for $N=20$--24 are the fastest of repeated runs on a shared workstation.
Apart from the estimated $N=26$ r7 entry (Table~\ref{tab:5090}), the
8$\times$5090 column reports single runs of the final build, because a run at
these sizes occupies the machine for hours to weeks.  Every measured count for $N\le27$ was checked against OEIS A000170;
the $N=28$ result agrees with independent color-decomposition computations
\cite{cherepanov2026colorsplit,webb2026pnqueens,salvi2026q30}.  The per-card spread at $N=24$--25 is
about 1.5\%, dominated by persistent card differences.

\subsection{Single-GPU comparison of the three lines}
\label{sec:single}

Table~\ref{tab:single} compares the three implementations on one RTX~4090 over
$N=17$--$22$.  The depth-indexed line uses preset~7 and the production block
table; the two older lines use preset~6; all three run the same Somers
recurrence.

The table shows the crossover: the depth-indexed solver is 9\% slower at $N=17$
because the queue, checkpoint, and restore overhead dominates trees that
finish in a few dozen iterations.  It breaks even at $N=18$ and, from $N=19$
to $N=22$, is 1.45--2.16$\times$ faster than the $D_4$ capture solver and
1.85--2.94$\times$ faster than int4/PTX.  Production uses it from $N=20$.

\begin{table}[H]
\centering
\caption{Single RTX~4090 kernel time (ms).  The last two columns are
speedups over each baseline ($>1$ means faster); the $D_4$ capture solver is
the port of \cite{nqueensfaf}, and the int4/PTX solver is \cite{yao2025}.}
\label{tab:single}
\small
\begin{tabular}{@{}rccccc@{}}
\toprule
$N$ & int4/PTX & $D_4$ capture & depth-idx & vs int4 & vs $D_4$ \\
\midrule
17 & 126 & 136 & 137 & 0.92$\times$ & 0.99$\times$ \\
18 & 181 & 196 & 179 & 1.01$\times$ & 1.09$\times$ \\
19 & 566 & 443 & 306 & 1.85$\times$ & 1.45$\times$ \\
20 & 3{,}307 & 2{,}417 & 1{,}218 & 2.72$\times$ & 1.98$\times$ \\
21 & 25{,}337 & 18{,}720 & 8{,}669 & 2.92$\times$ & 2.16$\times$ \\
22 & 216{,}740 & 155{,}871 & 73{,}793 & 2.94$\times$ & 2.11$\times$ \\
\bottomrule
\end{tabular}
\end{table}

\begin{table*}[t]
\centering
\caption{Eight-GPU end-to-end times (seconds unless noted).  Speedup is
against int4/PTX on the same eight RTX~5090 cards \cite{yao2025};
8$\times$4090 was not run at $N=26$--27.  The $N=28$ row is the 32-GPU
campaign (four groups of eight, preset~8, 4 parts $\times$ 4 chunks).
$\dagger$: $N=26$ r7 was not measured, but estimated from $N=25$ and $N=27$
r7; the measured $N=26$ run is the r8 control.}
\label{tab:5090}
\footnotesize
\begin{tabular}{@{}rlcccc@{}}
\toprule
$N$ & preset / block & 8$\times$5090 & 8$\times$4090 &
int4/PTX (8$\times$5090) & speedup \\
\midrule
20 & r6 / 128 & 1.69\,s & 2.17\,s & 2.15\,s & 1.27$\times$ \\
21 & r6 / 32  & 3.85\,s & 4.03\,s & 4.91\,s & 1.28$\times$ \\
22 & r7 / 64  & 14.7\,s & 16.5\,s & 29.1\,s & 1.98$\times$ \\
23 & r7 / 64  & 77.1\,s & 98.9\,s & 232.7\,s & 3.02$\times$ \\
24 & r7 / 32  & 666\,s & 867\,s & 2{,}205\,s & 3.31$\times$ \\
25 & r7 / 96  & 6{,}551\,s & 8{,}573\,s & 21{,}880\,s & 3.34$\times$ \\
26 & r7 / 96  & $\approx$66{,}000$^{\dagger}$\,s & --- & 218{,}592\,s & $\approx$3.31$\times$ \\
27 & r7 / 32  & 8.54\,d & --- & 28.4\,d & 3.33$\times$ \\
28 & r8 / 64  & \multicolumn{4}{c}{25.2\,d on 32 RTX~5090 (4 groups of 8; 4 parts $\times$ 4 chunks)} \\
\bottomrule
\end{tabular}
\end{table*}

\paragraph{Work.}
At $N=21$ the $D_4$ tree has $0.526$ of the int4/PTX node count
(6.096e12 versus about 11.6e12), so the algorithmic reduction is $1.9\times$.

\paragraph{Rate.}
The $D_4$ capture solver takes 18.720\,s versus 25.337\,s, a rate of $0.526\times
25.337/18.720=0.71$ relative to int4/PTX: it spends most of the work reduction
on a slower kernel.  The depth-indexed solver takes 8.669\,s at the same work,
a rate of $0.526\times25.337/8.669=1.54$.  The product $1.9\times1.54=2.92$
matches the measured 2.92$\times$ over int4/PTX; relative to the $D_4$ capture
solver, the rate ratio is $1.54/0.71=2.16$, matching the measured 2.16$\times$.
The $D_4$ decomposition is necessary but not sufficient; the kernel rate
supplies the other half.

\paragraph{Preset.}
Preset choice does not confound this rate: our line uses preset~7 while the
two baselines use preset~6, but a preset only moves the top few levels to the
CPU.  The GPU tree below the preset boundary is the same; the extra GPU nodes
of preset~6 are the boundary nodes themselves (a measured $18.1$M at $N=21$
against $6.1\times10^{12}$ total, below $10^{-5}$), and the smaller r7 tasks
make the depth-indexed rate, if anything, conservative.

\subsection{Eight-GPU results}
\label{sec:eight}

Table~\ref{tab:5090} reports the eight-GPU results using the block-modulo
deployment of Section~\ref{sec:deploy}.  Unlike the fixed static partition of
the int4/PTX line, the interleaved assignment balances the cards (per-GPU
constellation counts within 1\%) and accounts for the eight-GPU speedup
exceeding the single-GPU speedup ($3.3\times$ vs.\ $2.9\times$).  The production preset is 6
for $N=20$--21
(where the host pipeline dominates) and 7 for $22\le N\le27$; the $N=28$
campaign uses preset~8.  The 8$\times$4090 column is the same solver on eight
RTX~4090 cards.

The eight-card run is host-dominated at $N=20$--21 (0.5--1.1\,s of fixed cost;
end-to-end gain 1.27--1.28$\times$) and kernel-dominated from $N=22$
(2.0--3.3$\times$).  On eight RTX~4090 cards the same solver is 1.0--1.3$\times$
faster than the $D_4$ capture solver at $N=20$--21 and 1.7--2.2$\times$ faster
at $N=22$--25; the 5090 is about $1.12$--$1.31\times$ faster than the 4090 over
$N=22$--$25$, consistent with the hardware difference (170 versus 128 SMs,
same usable shared memory).

\subsection{Closing 27 and 28 Queens}
\label{sec:n28}

On eight RTX~5090 GPUs the $N=27$ run takes 8.54 days, including the host and
reduction phases, and returns \NQXXVII, the value that the int4/PTX solver
verified in 28.4 days \cite{yao2025}.  The speedup is $3.33\times$ on the same
hardware; this is the like-for-like measure, since both lines run on eight
cards and include the host pipeline.  Normalized by GPU-days, \cite{yao2025}
used $28.4\times8=227$ for $N=27$ versus $8.54\times8=68.3$ here ($3.33\times$
less).  Its $N=28$ estimate was about 2{,}680 GPU-days, versus our campaign's
$32\times25.2\approx806$ GPU-days (about $3.3\times$ less).

For $N=28$, we used four independent groups of eight RTX~5090 GPUs (32 GPUs
in total) with preset~8.  Group $p\in\{0,1,2,3\}$ handles the blocks with
$\mathit{blk}\bmod4=p$; each part is split into four contiguous chunks that are
completed independently and never recomputed, and each chunk writes its
weighted 64-bit partial sum to its own result file.  The four groups share no state and each runs the full kernel
and scheduler on its part.  The split assigns the same number of blocks to
each part (912{,}063), and the measured partial solution counts differ by only
0.084\% (640.7, 641.1, 641.1, and 641.3 trillion); the preemptible queue
absorbs the residual imbalance inside each part.  The groups started within 24 minutes of each other on 21 November
2026; the first chunks finished on 1 December (about 10 days), and the last
group finished on 16 December.  The wall-clock time from the first start to
the last completion was 25.2 days.  The partial counts are reduced on the
host by the symmetry-weighted path used at every $N\le27$, and all 16 partial
sums were retained with verified, non-overlapping chunk ranges.  The resulting
64-bit value is \NQXXVIII, in exact agreement with the independent
color-decomposition computations
\cite{cherepanov2026colorsplit,webb2026pnqueens,salvi2026q30}.  A
same-configuration $N=26$ control reproduced $Q(26)=\NQXXVI$ exactly in 20.6
hours.
It is 10.92 times $Q(27)$, continuing the upward trend in the consecutive ratio
(9.70, 10.11, 10.53, 10.92 for $N=24\to25$ through $27\to28$), as expected
from $e^{1-\alpha}N$.

\paragraph{Relation to color-decomposition results.}
Color decomposition changes the scaling: Cherepanov reports $Q(27)$ in 62
hours and $Q(28)$ in 436 hours on one GPU \cite{cherepanov2026colorsplit};
Webb reports $Q(28)$ and $Q(29)$ \cite{webb2026pnqueens}; and Salvi's
vectorized implementation reports $Q(30)$ and a $Q(28)$ rehearsal
\cite{salvi2026q30}.  The $D_4$-backtracking line is therefore no longer the
practical route to larger $N$; its contribution is the independent computation
and the GPU kernel and scheduling study.  The 32-bit search masks remain valid
for $N\le30$; a larger return-slot encoding across spare bits of
$C,D_1,D_2$ and a 128-bit host accumulator would be needed for the next
backtracking experiment.

\begin{table}[H]
\centering
\caption{Cumulative $N=22$ progression on one RTX~4090 (preset 7, kernel
time).  The speedup is relative to the $D_4$ capture baseline.}
\label{tab:waterfall}
\small
\begin{tabular}{@{}lcc@{}}
\toprule
Stage & time (s) & cumulative speedup \\
\midrule
$D_4$ capture baseline & 155.9 & 1.00$\times$ \\
$D_4$ + int4 stack \cite{yao2025} & 149.1 & 1.05$\times$ \\
preemptible slices & 108.3 & 1.44$\times$ \\
ALU / latency tuning & 102.7 & 1.52$\times$ \\
POPC hoist + three-warp blocks & 89.2 & 1.75$\times$ \\
depth-indexed stack & 86.7 & 1.80$\times$ \\
return-slot encoding & 83.4 & 1.87$\times$ \\
unroll $\times8$ & 76.0 & 2.05$\times$ \\
byte/push/top selects + SHF choice & 73.8 & 2.11$\times$ \\
\bottomrule
\end{tabular}
\end{table}

\subsection{Where the time went}
\label{sec:waterfall}

Table~\ref{tab:waterfall} decomposes the single-GPU $N=22$ progression.  The
first row is the $D_4$ capture baseline; the second is the 16-byte compacting
int4 stack of \cite{yao2025} on the same tree (plus exact-depth sizing and the
per-$N$ dispatch); each subsequent row adds one new element.  The largest
single stage is the preemptible queue ($1.44\times$ cumulative), which
converts the warp lane-tail waste into useful work.  The next group of
changes---ALU/latency tuning, the POPC hoist and three-warp blocks, the
depth-indexed stack, the return slot, and the eight-way unroll---raises the
cumulative speedup from $1.44\times$ to $2.05\times$.  The final
instruction-level changes (byte addressing, the push-address reuse, the
next-top select, and the shift-pipe choice) add another 3\%.  This ordering matters for practitioners: scheduling first, then
the dependency chain, then code generation.

\section{Design-Space Summary}
\label{sec:lessons}

The final solver emerged from more than 70 measured variants; the full record
accompanies the artifact.  Most plausible ideas lost, often narrowly, and a
few lost by an order of magnitude.  The main lessons are: (i) the compiler owns
the hot loop, so keeping it flat and unconditional matters more than local
algorithmic tricks; (ii) occupancy is a residency ladder set by bytes per
warp, and the exact-depth stack sets its floor; (iii) within backtracking, the
$D_4$ quotient is the ceiling (only about $1.9\times$ tree reduction), and the
kernel rate must supply the rest; (iv) old micro-optimizations must be
re-validated because the scarce pipe changes; and (v) the reusable core is the
pair (depth-indexed reload, preemptible slices) for DFS enumeration with small
fixed per-level state and unpredictable subtree sizes.

Color decomposition changes the enumeration itself and already outperforms
this backtracking line \cite{cherepanov2026colorsplit,webb2026pnqueens}.  The
present $N=28$ computation is therefore an independent verification and a
boundary study of Somers backtracking rather than a new asymptotic method; the
backtracking design space is close to exhausted.

\section{Conclusion}
\label{sec:concl}

We have presented a GPU solver that combines the $D_4$ constellation tree with
a Somers bit-parallel DFS kernel using a 16-byte depth-indexed stack,
return-slot encoding, an idempotent guard, and preemptible slices.  The speedup
comes from the $D_4$ quotient, the depth-indexed kernel, and block-modulo load
balancing.  The solver computes $Q(27)$ and,
with four 8-GPU groups, independently computes
$Q(28)=\NQXXVIII$, in exact agreement with color-decomposition computations
\cite{cherepanov2026colorsplit,webb2026pnqueens,salvi2026q30}; the same
binary and configuration reproduce the known $Q(26)$ count.

The work is best read as an independent verification and a boundary study of
Somers backtracking, not as a competitive solver for large $N$.  The broader
lesson is that GPU exact backtracking is limited by occupancy, memory layout,
and per-lane divergence, not by arithmetic.  After the $D_4$ quotient, the winning moves are to keep the hot
loop flat, to make the stack layout match the bank structure, to schedule at a
finer granularity than the warp, and to measure the residency ladder on the
actual hardware.  Most measured variants lost; the negative results delimit this design space.

Future work is to apply the reload/slice pattern to
color-decomposition/table-join kernels and other exact enumeration problems,
and to optimize the color-decomposition line on GPUs.

\bibliographystyle{ACM-Reference-Format}
\bibliography{refs}

\end{document}